# Global Optimization of an eVTOL Rotor Blade Using a Genetic Algorithm

Rahul Kumar[*] and Ramkumar Pathmanabhan[†]

*[a] Ubifly Technologies Private Limited, Chennai, Tamilnadu-600113, India*

** Aerodynamic Engineer, Ubifly Technologies Private Limited, Chennai, Tamilnadu-600113, India. Corresponding Author: rahul.kumar@eplane.ai.*

*† Team Lead, Ubifly Technologies Private Limited, Chennai, Tamilnadu-600113, India.*

## ABSTRACT

This study presents a real-coded genetic algorithm (GA) for the shape optimization of eVTOL rotor blades, built directly around a three-dimensional discrete vortex method (DVM) for aerodynamic performance prediction. The present method poses the blade chord and twist distributions as free design variables and evaluates every candidate blade with a vortex-ring panel representation of the rotor: the blade surface is discretized into an N (spanwise) × M (chordwise) grid of quadrilateral vortex-ring panels, the bound circulation is obtained by solving the Biot-Savart influence-coefficient system with a classical Kutta condition enforced at the trailing edge, and the resulting panel pressure distribution is integrated via the unsteady Bernoulli equation to obtain thrust, torque, and power directly from the three-dimensional circulation field. The blade chord and twist perturbations are parameterized at eight radial control points each, smoothed by a moving-average filter and interpolated onto the blade using shape-preserving piecewise cubic Hermite (PCHIP) interpolation, giving sixteen real-valued design variables. The GA itself follows established real-coded operators, simulated binary crossover (SBX) and polynomial mutation together with tournament selection and elitism. The fitness function minimizes rotor torque subject to a penalized thrust-matching constraint and a second-difference smoothness penalty that suppresses non-physical, oscillatory chord and twist shapes. The baseline blade for this study is the previously optimized chord and twist geometry, developed using an Adkins-Liebeck design procedure. This geometry was applied to a five-bladed eVTOL rotor with a hub cutout ratio of 0.2, and evaluated at a high-inflow vertical-flight benchmark condition with an advance ratio ($J$) of 0.6076, a thrust coefficient ($C_T$) of 0.14107, a torque coefficient ($C_Q$) of 0.02052, and a propulsive efficiency ($\eta$) of 66.48%, representative of the departure or approach phase of an eVTOL mission. The GA converges within 100 generations to a further-refined blade that reduces torque and power by 10.43% and increases propulsive efficiency from 66.48% to 73.78%, while thrust is matched to within 0.62% of the baseline, well inside the ±2% tolerance band. The results demonstrate that coupling a real-coded GA directly to a three-dimensional vortex-ring DVM provides an effective design-space search tool for further chord and twist refinement even starting from an already optimized baseline, and the paper discusses the resulting thrust-matching and torque-reduction trade-off inherent to the penalty-based fitness formulation.

# I. INTRODUCTION

Electric vertical take-off and landing (eVTOL) aircraft are now the leading concept for urban and regional air mobility. They promise quiet, runway-independent, point-to-point travel from small vertiports in dense cities [1]. Unlike a conventional aircraft, an eVTOL carries its entire propulsive energy onboard as battery mass. Battery specific energy is still far below that of aviation fuel. So, aircraft-level range, payload, and mission economics depend heavily on how efficiently that stored energy is turned into thrust [2]. The rotor is exactly this conversion device. Its disc loading, planform, and induced-loss distribution decide how much battery energy becomes useful thrust rather than swirl and profile loss. Recent multidisciplinary design studies show that propulsion-and-battery redesign alone can cut total mission energy by over 11.44% [2]. This shows how strongly aircraft performance depends on propeller-level design. The sensitivity is even sharper for eVTOL rotors than for fixed-wing propellers. A single blade set must work well across very different regimes: near-static hover and high-disc-loading climb at one extreme, and forward, edgewise, or high-advance-ratio cruise at the other. So, a design optimized for only one condition, such as the high-inflow vertical-flight case studied here, may still fall noticeably short of what is achievable [3], [4]. This efficiency sensitivity, not just academic interest in rotor aerodynamics, is why chord and twist optimization is treated here as a genuine search problem rather than a single-pass sizing exercise.

The classical starting point for propeller design is one-dimensional momentum (actuator-disc) theory. Betz extended it to the condition of minimum induced loss for a given thrust. Glauert then formalized this within a combined blade-element/momentum framework [5], and Prandtl corrected it for a finite number of blades with his tip-loss factor [6]. Adkins and Liebeck [7] turned this classical theory into a direct, closed-form design procedure for minimum-induced-loss propellers. It remains one of the most widely used starting points for propeller design today. The baseline blade used in the present study was itself obtained this way, using an Adkins-Liebeck blade-element-momentum-theory (BEMT) design procedure in a companion study by the present authors [8]. BEMT-based design and analysis keep being extended for eVTOL and urban/advanced-air-mobility (UAM/AAM) use. Tai *et al.* [9] recently reformulated BEMT with a new velocity factor. It removes the numerical singularity that classical BEMT shows at the low inflow speeds typical of hover and near-hover eVTOL flight, and extends the corrected formulation to non-axial inflow and descent-flight conditions, validated to within 14% of CFD across a tilt-propeller mission profile and a lift-and-cruise UAM propeller database. Qiao *et al.* [4] used a BEMT-based framework, corrected for upper-rotor wake effects via actuator-disc CFD, to optimize contra-rotating eVTOL propeller pairs. Blade-shape redesign at matched rotor speed gave a 5.9% gain in thrust-to-power ratio, with a further 5.3% gain from matching the torque split between the two rotors, roughly 11% combined from these two design levers. Blade-shape and speed-split redesign alone gave them several percent gain in thrust-to-power ratio. Even so, these BEMT-based methods remain fundamentally single-pass or locally-corrected tools. Each blade station is treated largely as an independent strip, coupled only through the induced-velocity field of the momentum balance, not through a fully resolved three-dimensional circulation field. Other routes have tried to move past this single-pass limit. These include fast, differentiable BEMT formulations embedded directly inside gradient-based optimizers [10], and multi-fidelity strategies that scan the design space with a low-order model before re-checking a few promising candidates with a higher-fidelity CFD or vortex-particle solver [11], [12]. The present study instead keeps a global, population-based search, but couples it directly, at every candidate evaluation, to a fully three-dimensional, panel-resolved solver rather than a strip or surrogate model, as discussed further below.

Genetic algorithms (GA) suit this problem well: they are population-based and derivative-free, and can combine thrust matching, torque minimization, and smoothness in one fitness function rather than a closed-form design relation. Deep et al. [13] established the real-coded operators used here in spirit, Laplace crossover and power mutation, which avoid the Hamming-cliff problem of binary coding and became standard for later real-coded GAs, including rotor-blade optimization, and were later shown, in extended form, to outperform competing real-coded and random-search algorithms across the majority of a 20-problem benchmark suite. Katoch et al. [14] reviewed GA variants and noted that hybrid, self-adaptive operators remain an active area. In rotorcraft work, Lim et al. [15] used a multi-objective GA to optimize UH-60A rotor blade airfoils for combined hover and forward-flight power reduction, achieving rotor power reductions of up to 9.2% at high-speed cruise and 0.6% in hover, obtained by morphing the airfoil camber and thickness distribution across independent spanwise segments, later extended by Wenren et al. [16] to full blade-planform optimization. For eVTOL propellers, Sedelnikov et al. [17] optimized a Bézier-parameterized blade with differential evolution and validated it experimentally, reporting efficiency gains over comparable commercial propellers, while Shahjahan et al. [3] showed that ignoring transition flight understates the twist and tip-pitch changes needed to avoid retreating-blade stall. The present work adapts this same real-coded GA philosophy, with operators detailed in Section IV.

BEMT-family methods treat the blade as independent, radially-strip aerofoil sections, coupled only through an induced-velocity correction. Discrete-vortex methods (DVM) take a different approach. They represent the bound circulation and its trailing wake directly as a field of vortex elements obeying the Biot-Savart law. This traces back to the vortex-line idea behind Prandtl's lifting-line theory [6] and Glauert's vortex-theoretic treatment of the propeller [5]. Discrete-vortex and vortex-particle methods have kept maturing as tools for unsteady, three-dimensional, and low-Reynolds-number rotor and airfoil aerodynamics, directly relevant to eVTOL propulsion. Even as data-driven and machine-learning surrogates have gained ground for unsteady aerodynamic modeling more broadly [18] , physics-based vortex methods retain a distinct advantage in the low-data, high-fidelity regime that rotor design demands. Within the same DVM family, Narsipur et al. [19], [20] extended dynamic-stall and hovering/perching modeling, Ramanathan and Gopalarathnam [21] identified boundary-layer criticality as a predictor of leading-edge-vortex initiation, and Sudharsan et al. [22] compared stall-onset criteria. The approach also extends to flapping-wing [23], [24] and fish-like [25], [26] locomotion, underscoring the versatility of the vortex-ring representation used throughout the present study, and, at higher fidelity, Alvarez [27], [28] developed a meshless, reformulated vortex-particle LES method, applied to propeller–wing interactional aerodynamics relevant to multirotor eVTOL configurations. The present baseline blade itself comes from a companion study [8], which used a 3D DVM with an Adkins-Liebeck BEMT procedure to derive the chord and twist optimized here; being a single-pass synthesis, though, it cannot explore competing optima or trade off thrust and efficiency.

The present work adapts this same GA philosophy, real-valued chromosomes, fitness-based selection, crossover, and mutation, to a three-dimensional aerodynamic solver that evaluates an eVTOL rotor blade directly and physically within the optimization loop. The implementation here restricts the free variables to chord and twist alone, each represented by 8 radial control points (16 design variables in total), since these two distributions dominate rotor torque and thrust for a fixed aerofoil family and radius. The aerodynamic model is a three-dimensional discrete vortex method (DVM) that discretizes the entire blade surface into a grid of vortex-ring panels, solves the Biot-Savart influence-coefficient system for the bound circulation with a Kutta condition at the trailing edge, and integrates the resulting panel pressures through the unsteady Bernoulli equation to obtain thrust and torque. The GA operators themselves follow the simulated binary crossover (SBX) and polynomial mutation schemes standard in continuous-parameter evolutionary optimization [29], [30], together with tournament selection and elitism. We believe that this GA-DVM coupling offers a versatile tool for eVTOL rotor design, one capable of refining an already-good blade toward genuinely competing local optima, something a single-pass BEMT synthesis cannot do, while keeping the full three-dimensional aerodynamics inside the search itself rather than treating it as a downstream check.

## II. NUMERICAL METHODOLOGY: THREE-DIMENSIONAL DISCRETE VORTEX METHOD

The aerodynamic model used inside the GA fitness evaluation, and throughout this paper, is a three-dimensional discrete vortex method (DVM) in which the entire rotor blade surface is discretized into quadrilateral vortex-ring panels. Every radial station is fully coupled to its neighbours through a shared bound and wake vortex system, and the trailing-edge condition is closed with the Kutta condition.

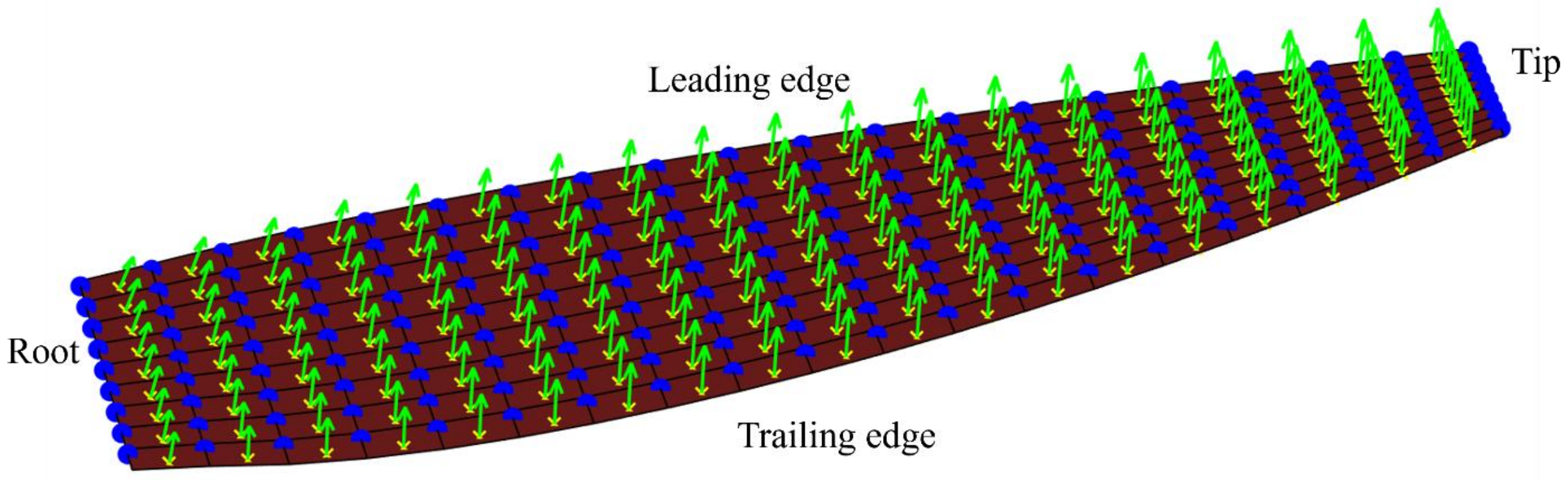

**Fig. 1. Vortex ring and collocation point layout on the rotor blade panel discretization.**

### A. Vortex-Ring Panel Discretization

The rotor blade is divided into an $N \times M$ grid of quadrilateral panels, with N panels distributed along the span and M panels along the chord (Fig. 1). The bound circulation on the blade and the associated vortex wake is represented using vortex-ring elements: the leading segment of each panel's vortex ring is placed at the quarter-chord location, while the collocation point, at which the no-penetration boundary condition is enforced, is located at the three-quarter-chord position of the same panel. The normal vector $n$ is defined at the collocation point. Every chordwise row of panels at a given span station carries its own resolved chordwise pressure distribution, and every spanwise station is coupled to its neighbors directly through the influence-coefficient.

## B. Vortex Dynamics and the Biot-Savart Law

The three-dimensional, incompressible flow field is governed by the vorticity transport equation,

$$\frac{\partial \Omega}{\partial t} + \mathrm{u} \cdot \nabla \Omega = \Omega \cdot \nabla \mathrm{u} + \nu \nabla^2 \Omega, \tag{1}$$

where $\mathrm{u}(\mathrm{x}, t)$ is the velocity field and $\Omega(\mathrm{x}, t) = \nabla \times \mathrm{u}$ is the vorticity field. Under the potential-flow assumption adopted here, the diffusion term $(\nu \nabla^2 \Omega)$ is neglected, while the vortex stretching and tilting term $(\Omega \cdot \nabla \mathrm{u})$, essential for three-dimensional rotating-blade flows, is retained, giving the Lagrangian vorticity evolution equation

$$\frac{D\Omega}{Dt} = \Omega \cdot \nabla \mathrm{u} \tag{2}$$

A Lagrangian approach is used to track the evolution of the wake vortices shed from the blade. The velocity induced $(\overrightarrow{dv})$ by a finite vortex segment of circulation $\Gamma$ and length $dl$ at a point located a distance $r$ away follows the Biot-Savart law,

$$\overrightarrow{dv} = \frac{\Gamma}{4\pi} \left[ \frac{\overrightarrow{dl} \times \vec{r}}{|\vec{r}|^3} \right] \tag{3}$$

## C. Influence-Coefficient System

The influence coefficient $a_{KL}$ quantifies the normal velocity induced at collocation point $K$ by a unit-strength vortex ring $L$,

$$a_{KL} = (u, v, w)_{KL} \cdot \mathrm{n}_K \qquad (4)$$

Enforcing zero normal flow through the blade surface at every collocation point yields the linear system

$$\sum_{L=1}^{m} a_{KL} \ \Gamma_L = \mathrm{RHS}_K, \text{for } K = 1,2, \ldots, m \qquad (5)$$

with $m = M \times N$, and the right-hand side accounting for the normal component of the freestream velocity and the velocity induced by the entire wake structure at collocation point $K$,

$$\mathrm{RHS}_K = -[\mathrm{U}(t) + \mathrm{u}_w]_K \cdot \mathrm{n}_K \qquad (6)$$

where $\mathrm{U}(t)$ is the kinematic velocity of the blade due to its own motion and $\mathrm{u}_w$ is the velocity induced by all wake vortex elements. The system is assembled in matrix form as $A\Gamma = b$ and solved for the unknown bound-circulation vector $\{\Gamma_1, \Gamma_2, \ldots, \Gamma_m\}^T$. The trailing-edge condition required to close this system is the Kutta condition: the strength of the vortex ring newly shed from the trailing edge at each step is set equal and opposite to the bound circulation of the adjacent trailing-edge panel, $\Gamma_{wake} = -\Gamma_{TE}$, consistent with Kelvin's circulation theorem [31].

## D. Numerical Solution Procedure

The three-dimensional discrete vortex method (DVM) serves as the aerodynamic solver throughout the genetic algorithm optimization process. During the optimization, a population of 60 candidate blades is evolved over 100 generations, requiring approximately 6,000 aerodynamic evaluations to identify the optimum blade geometry. For each candidate blade, the blade surface is discretized into vortex-ring panels, the bound circulation is obtained by solving the Biot–Savart influence-coefficient system with the classical Kutta condition, and the resulting pressure distribution is integrated to compute the thrust, torque, and propulsive efficiency. To keep the optimization computationally efficient, the aerodynamic evaluation within the GA returns only the integrated performance quantities ($C_T$, $C_Q$, and $\eta$) required by the fitness function. After the optimization converges, a complete three-dimensional DVM analysis is performed for the selected optimum blade to obtain detailed aerodynamic quantities, including panel-wise circulation, pressure distribution, Reynolds number, and angle-of-attack distributions for post-processing and performance assessment. This approach enables efficient evaluation of thousands of candidate blade geometries while retaining the aerodynamic fidelity of the three-dimensional DVM.

## E. Aerodynamic Load Calculation

Once the bound circulation distribution is determined, the pressure difference between upper and lower surface across each panel is computed from the unsteady Bernoulli equation, following the standard DVM formulation of Katz and Plotkin [31],

$$\Delta p_{ij} = \rho \left\{ [\mathrm{U(t)} + \mathrm{u}_w]_{ij} \cdot \tau_i \frac{\Gamma_{i,j} - \Gamma_{i-1,j}}{\Delta c_{ij}} + [\mathrm{U(t)} + \mathrm{u}_w]_{ij} \cdot \tau_j \frac{\Gamma_{i,j} - \Gamma_{i,j-1}}{\Delta b_{ij}} + \frac{\partial}{\partial t} \Gamma_{i,j} \right\} \tag{7}$$

where $\tau_i$, $\tau_j$ are the chordwise and spanwise panel tangential vectors and $\Delta c_{ij}$, $\Delta b_{ij}$ are the panel chord and span. Summing the pressure contributions over all $N \times M$ panels gives the total thrust and torque,

$$
\begin{aligned}
T = {} & \sum_{j=1}^{N} \sum_{i=1}^{M} \Delta\, p_{ij}\, S_{ij} \cos \alpha_{ij}\,, D \\
& + \sum_{j=1}^{N} \sum_{i=1}^{M} \rho \left[ (w_{ind} + w_w)_{ij} (\Gamma_{i,j} - \Gamma_{i-1,j}) \Delta b_{ij} + \frac{\partial \Gamma_{ij}}{\partial t} \Delta S_{ij} \sin \alpha_{ij} \right],
\end{aligned}
\tag{8}
$$

$$
\begin{aligned}
Q = {} & \sum_{j=1}^{N} \sum_{i=1}^{M} \left( \Delta p_{ij}\, S_{ij} \sin \alpha_{ij} \cdot r_j \right) \\
& + \sum_{j=1}^{N} \sum_{i=1}^{M} \rho \left( (w_{ind} + w_w)_{ij} \left( \Gamma_{i,j} - \Gamma_{i-1,j} \right) \Delta b_{ij} + \frac{\partial \Gamma_{ij}}{\partial \mathrm{t}} \Delta S_{ij} \cos \alpha_{ij} \right) \\
& \cdot r_j,
\end{aligned}
\tag{9}
$$

where $\Delta S_{ij}$ is the panel area, $\alpha_{ij}$ is the local panel angle of attack, and $w_{ind}$, $w_w$ are the induced and wake downwash contributions at each panel. The local section Reynolds number, $Re_j = W_j\ c_j / \nu$, where $c_j$ is the local chord and $\nu$ is the kinematic viscosity. The local effective angle of attack are computed at each spanwise station $j$ directly from the resultant velocity $W_j$ and induced angle produced by the three-dimensional circulation solution. For comparison, thrust, torque, and power are reduced to standard non-dimensional coefficient form using the rotor diameter $D$ and rotational speed $n = \Omega/(2\pi)$ as reference scales, together with the advance ratio $J$ and propulsive efficiency $\eta$, summarized in Table 1.

**Table 1. Non-dimensional coefficients employed throughout this work.**

| Symbol | Definition | Description |
| --- | --- | --- |
| $J$ | $U_\infty / (nD)$ | Advance ratio |
| $C_T$ | $T / (\rho n^2 D^4)$ | Thrust coefficient |
| $C_Q$ | $Q / (\rho n^2 D^5)$ | Torque coefficient |
| $C_P$ | $P / (\rho n^3 D^5) = 2\pi C_Q$ | Power coefficient |
| $\eta$ | $J \cdot C_T / C_P$ | Propulsive efficiency |

## III. VALIDATION OF THE DISCRETE VORTEX METHOD

The DVM framework was validated against wind-tunnel experimental data obtained from testing at the Indian Institute of Science, Bengaluru [8], across four advance ratios $J$ = 0.4430–0.7752, giving $C_T$ deviations of 2.00-3.67% and $C_Q$ deviations of 7.99-12.98%; against CFD predictions across a wider envelope of rotational speeds and advance ratios, giving $C_T$ deviations of 3.2–5.1%; and by an examination of the spanwise circulation distribution at both static and forward-flight conditions. Full details of the wind-tunnel setup and results and the CFD comparison are provided in Sections S1-S2 of the Supplementary Material. These results confirm that the $C_T$ predictions, the primary quantity constrained by the GA fitness function of Section IV.E, show consistently low error (2.0–5.1%) across both experimental and CFD benchmarks.

## IV. GENETIC ALGORITHM FORMULATION

The optimizer used here is a real-coded genetic algorithm, following the general approach established for real-valued chromosomes [13]. Instead of binary strings, each chromosome is a vector of real numbers. This avoids a known problem with binary encoding called the Hamming-cliff effect, and it lets the algorithm make both large, exploratory changes and small, fine-tuning changes using the same representation.

## A. Design Variable Parameterization

This study focuses on chord and twist distributions, the two parameters that most strongly influence torque and thrust. The blade sections use the E423 aerofoil throughout the span, a high-lift, low-Reynolds-number section well suited to the Re = $2.6×10^5$-$1.3×10^6$ range encountered along this rotor; the two-dimensional lift- and drag-coefficient polars for the E423 section used to characterize local blade-section behavior are provided in the Supplementary Material (Section S3). Eight radial control-point locations are distributed uniformly between the root cut-out radius $r_{root}$ and the blade tip radius $R$:

$$r_{cp} = linspace(r_{root}, R, 8) \qquad (10)$$

The baseline chord and twist values at these eight stations, $c_0$ and $\beta_0$, are obtained by cubic-spline interpolation of the baseline blade geometry. The GA chromosome itself is a 16-element real vector (8 fractional chord perturbations $\Delta c \in [-20\%, +20\%]$ and 8 absolute twist perturbations $\Delta\beta \in [-5°, +5°]$) rather than the perturbed quantity itself, so that the GA always searches in a bounded neighborhood of a known-reasonable baseline rather than an unconstrained design space. Before being applied, each control-point perturbation vector is passed through a three-point moving-average filter, The filter in Eq. (11) is applied to interior control points only, and the resulting smoothed chord and twist control-point values are mapped onto the full N-station blade grid using shape-preserving piecewise cubic Hermite interpolation (PCHIP), which by construction does not overshoot or oscillate between knots. This combination of moving-average smoothing and monotone PCHIP interpolation ensures smooth, taper-consistent geometry implicitly through the interpolation and filtering scheme rather than through explicit inequality constraints on the control-point values.

$$\tilde{v}_k = 0.25v_{k-1} + 0.5v_k + 0.25v_{k+1} \qquad (11)$$

Here, $v_k$ denotes the pre-filter chord or twist perturbation gene value at the $k^{th}$ of the eight radial control points (i.e., $\Delta c_k$ or $\Delta \beta_k$, filtered separately for the chord and twist vectors), and $\tilde{v}_k$ is the corresponding filtered value.

## B. Simulated Binary Crossover (SBX)

Crossover combines two parent chromosomes $p_1$ and $p_2$ using the simulated binary crossover operator of Deb and Agrawal [30], applied independently, gene-by-gene, with probability 0.5 per gene and an overall crossover probability of 0.85 per mating event:

$$\beta = (2u)^{\frac{1}{(\eta_c+1)}}, u \leq 0.5;\ \beta = [1/(2(1-u)]^{\frac{1}{(\eta_c+1)}}, u > 0.5 \quad (12)$$

$$c_1 = \frac{1}{2}[(1+\beta)p_1 + (1-\beta)p_2], c_2 = \frac{1}{2}[(1-\beta)p_1 + (1+\beta)p_2] \qquad (13)$$

Here $u$ is a uniformly-distributed random number, $u \sim U(0,1)$, drawn independently for each gene; $\beta$ is the SBX spread factor of Eqs. (12)-(13), a dimensionless quantity distinct from the twist perturbation $\Delta\beta$ of Section IV.A, that determines how far each child gene lies from its parents; and $c_1$, $c_2$ are the two resulting offspring (children) chromosomes produced from parents $p_1, p_2$. with distribution index $\eta_c$ = 15, a moderate value chosen to keep most children close to the parents (favoring exploitation) while still occasionally producing children that lie outside the parent interval. This is conceptually similar to the Laplace crossover (LX) of Deep et al. [13], which also produces children both inside and outside the segment joining the two parents, but using a Laplace-distributed spread parameter. SBX instead uses a single tunable parameter, $\eta_c$, rather than the separate location and scale parameters of the Laplace form, trading some control over the offspring distribution's shape for a simpler, single-parameter tuning process.

## C. Polynomial Mutation

Following crossover, each gene of each child is independently subjected to polynomial mutation [29] with per-gene mutation probability ($p_{mut}$) 0.15 and distribution index $\eta_m = 20$:

$$\delta = (2u)^{\frac{1}{(\eta_m+1)}} - 1, u \leq 0.5; \; \delta = 1 - [2(1-u)]^{\frac{1}{(\eta_m+1)}}, u > 0.5 \quad (14)$$

$$x_{child} = \min(\max(x + \delta \cdot (x^u - x^l), x^l), x^u) \qquad (15)$$

Here $\delta$ is the dimensionless mutation perturbation factor computed from the random draw $u$ and the distribution index $\eta_m$ in Eq. (14), $x$ is the parent gene value being mutated, $x^l$ and $x^u$ are the lower and upper bounds of that gene's allowed range (the corresponding chord or twist perturbation bound of Table 3), and $x_{child}$ is the resulting mutated gene value. Polynomial mutation plays the same conceptual role as the power mutation (PM) of Deep et al. [13]: both produce a perturbation distribution whose magnitude is controlled by a single index ($p$ in [13], $\eta_m$ here), with larger index values concentrating most mutations close to the parent and smaller values permitting wider excursions. The power mutation of [13] defines the mutated gene relative to whichever bound (upper or lower) is nearer the parent value, so that the direction of a given mutation depends on the parent's position within its allowed range. The polynomial mutation operator used in the present GA is symmetric about the parent by construction (the random draw $u$ determines only the sign and magnitude of $\delta$, with no dependence on the parent's position within its bounds) and therefore does not carry this directional dependence.

## D. Tournament Selection and Elitism

Parent selection uses $k = 4$ tournament selection: four members are drawn at random (without replacement) from the current population, and the fittest of the four is returned as a parent. With a tournament size of 4 evaluated independently for every parent draw, the probability that any individual member is never sampled in a given generation, and thus never given a chance to compete, is small. Elitism is applied directly: the two fittest members of the current population are copied unchanged into the next population before any crossover or mutation is performed, guaranteeing that the best-found torque value is monotonically non-increasing across generations, consistent with standard elitist real-coded GA practice [13].

## E. Fitness Function and Thrust-Constraint Penalty

The fitness function poses a constrained single-objective problem: minimize torque (equivalently, power, since $P = Q \cdot \Omega$ at fixed $\Omega$) subject to a thrust-matching requirement, smoothness, and bound constraints. The unconstrained objective is the negative torque ratio relative to the baseline torque $Q_{base}$,

$$obj = -Q/Q_{base} \quad (16)$$

and the thrust constraint is enforced through a quadratic exterior penalty on the fractional thrust violation beyond a ±2% tolerance band around the baseline thrust $T_{base}$:

$$viol = max(0, |T - T_{target}| - T_{total}) / T_{target} \quad (17)$$

A geometric smoothness penalty ($P_{smooth}$) is also applied directly to the chord control-point gene values, computed as the sum of squared second differences of the (unsmoothed) chord perturbation vector, which discourages alternating-sign, sawtooth-like patterns between adjacent control points that would otherwise survive the moving-average filter as visible waviness after PCHIP interpolation:

$$P_{smooth} = \Sigma(\Delta^2 \Delta c)^2 \quad (18)$$

Here $\Delta^2 \Delta c_k = \Delta c_{k+1} - \Delta c_k + \Delta c_{k-1}$ is the discrete second difference of the unsmoothed chord perturbation vector at the k-th control point, and the sum in Eq. (18) runs over the interior control points where this quantity is defined.

The overall fitness combines these three terms with a penalty weight of 8.0 on the squared thrust violation and 0.5 on the smoothness term:

$$Fit = -Q/Q_{base} - 8.0 \cdot viol^2 - 0.5 \cdot P_{smooth} \quad (19)$$

This formulation treats torque reduction as the sole primary objective and thrust matching as a constraint that is only 'soft' in the sense that it is penalized rather than strictly enforced; whenever a torque reduction is large enough to outweigh the (quadratically growing) thrust-violation penalty, the GA will accept some thrust shortfall.

## F. Population, Generations, and Algorithm Summary

**Table 2. Summarizes the GA configuration used in this study.**

| Parameter | Value |
| --- | --- |
| Population size | 60 |
| Number of generations | 100 |
| Design variables | 16 (8 $\Delta chord$ + 8 $\Delta twist$) |
| Chord perturbation bounds | −20% to +20% of baseline |
| Twist perturbation bounds | −5° to +5° |
| Crossover | Simulated binary crossover, $\eta_c$ = 15, $p_{cross}$ = 0.85 |
| Mutation | Polynomial mutation, $\eta_m$ = 20, $p_{mut}$ = 0.15 per gene |
| Selection | Tournament selection, $k$ = 4 |
| Elitism | Top 2 members retained unmutated each generation |
| Thrust-constraint tolerance | ±2% of baseline thrust (soft penalty, weight 8.0) |
| Smoothness penalty weight | 0.5 (second-difference of chord control points) |

The GA configuration used in this study is summarized in Table 2. Each generation proceeds as follows (Fig. 2): (i) the current population is ranked by fitness and the top two members copied unchanged into the new population; (ii) the remaining 58 slots are filled by repeatedly drawing two parents by tournament selection, applying SBX crossover with probability 0.85 (otherwise the parents are copied directly), and applying polynomial mutation to both resulting children; (iii) the new population replaces the old one and is re-evaluated through the 3D DVM integration of Section II.D; (iv) the best individual found so far across all generations is tracked, re-decoded, and re-evaluated through the full diagnostic 3D DVM pass for history logging. A single 60-member population is initialized uniformly at random within the perturbation bounds and evolved directly for the full 100 generations.

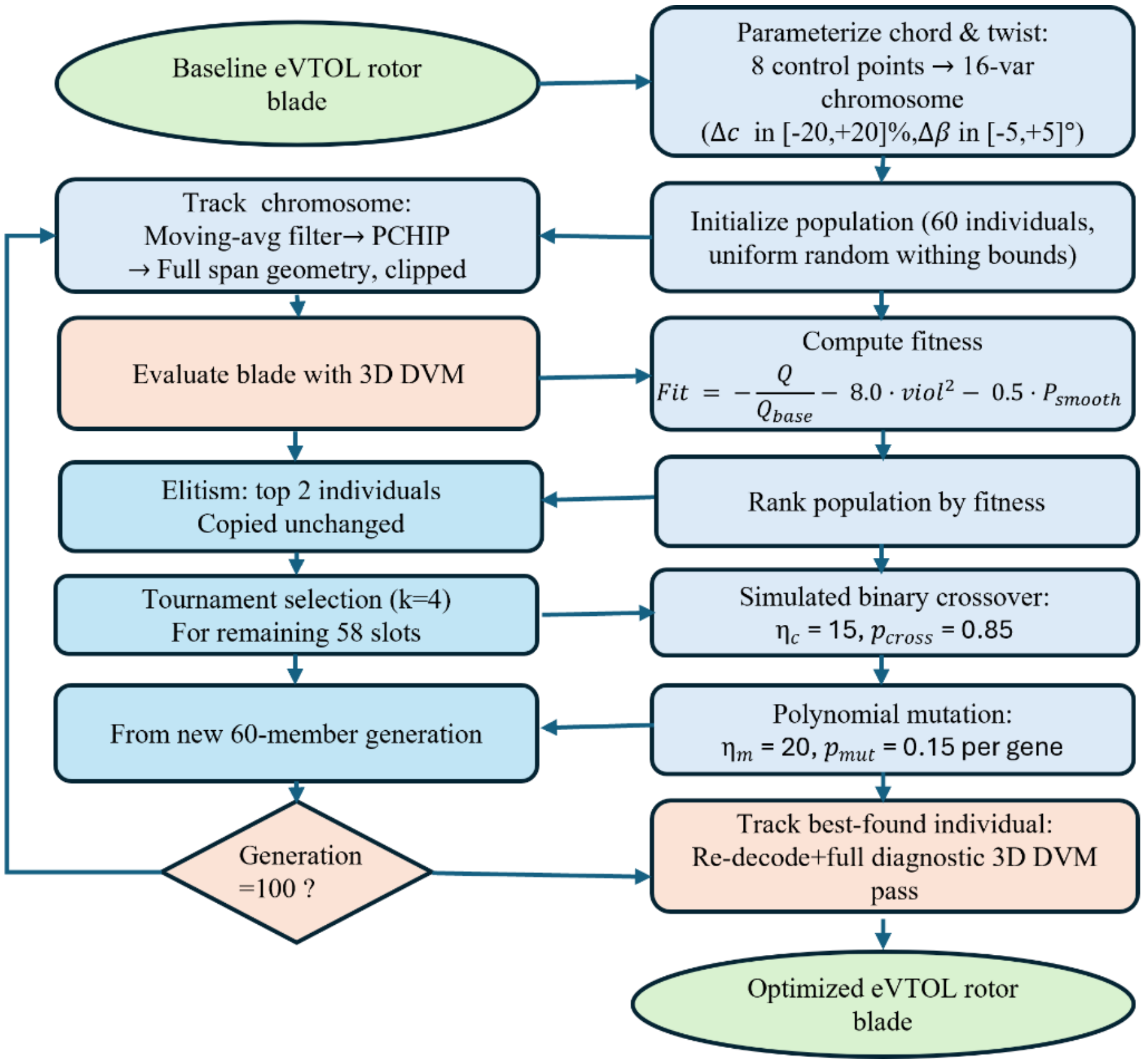

**Fig. 2. Genetic algorithm-DVM optimization workflow for the eVTOL rotor blade chord and twist design.**

The baseline blade used as the starting point for optimization in this study is the previously-optimized chord and twist geometry developed in the companion study [8] using an Adkins-Liebeck design procedure [7]. The operating point selected for this study is a high-inflow vertical-flight benchmark condition ($J = 0.6076$) consistent with the benchmark parameters established in [8], representative of the departure or approach phase of an eVTOL mission; this condition is close to the peak-efficiency region for a well-designed rotor. The rotor specification and operating condition are summarized as follows: a hub cutout ratio of $r_{root} = 0.2$, B = 5 blades, an advance ratio of $J = 0.6076$, an air density of $\rho = 1.225$ kg/m$^3$, and a kinematic viscosity of $\nu = 1.5 \times 10^{-5}$ m$^2$/s. The baseline performance, used as the reference for the GA's thrust target and torque-reduction objective, gives a baseline efficiency of 66.48%. Because the baseline itself is already the previously-optimized geometry from [8], the present GA's task is to find a further, incremental refinement of an already-good design rather than to fix a grossly under-performing starting point, which sets a comparatively high bar for the torque reduction reported in Section V.

# V. RESULTS AND DISCUSSION

## A. GA Convergence History

Figure 3 shows the convergence of the best and mean population fitness over the 100-generation run, together with the torque and thrust coefficients of the best-found individual at each generation. The best fitness rises monotonically by construction (elitism), from approximately - 0.93 at generation 1 to - 0.6675 at generation 100, while the population mean fitness starts substantially lower (around - 1.08) before rapidly closing the gap and tracking the best fitness closely from roughly generation 45 onward, indicating that the population converges toward a common region of the design space rather than maintaining persistent diversity. The torque coefficient of the best individual starts at $C_Q \approx 0.0205$ at generation 1, already close to the baseline value of 0.02052 despite the population being seeded at random within the perturbation bounds and decreases to $C_Q = 0.01838$ by generation 100, a reduction of about 10.3%. Most of this reduction is achieved within the first 60 generations, where $C_Q$ falls 0.0185, and only a further, slower refinement follows thereafter, a pattern broadly consistent with the general early-generation and late-generation mutation-strength balance expected of index-controlled mutation operators such as the power mutation of Deep et al. [13], where larger mutations dominate early exploration and smaller mutations dominate late-stage refinement, even though the present polynomial mutation operator achieves this balance through its fixed distribution index $\eta_m$ rather than through an explicitly time-varying mutation strength.

The thrust coefficient of the best individual follows a markedly different, non-monotonic path. It begins near $C_T \approx 0.1411$ at generation 1, dips to a local minimum of roughly $C_T \approx 0.1407$ around generations 8-10, then rises sharply and crosses above the baseline near generation 16-17. It continues climbing to a noisy double peak spanning generations 20-35, reaching a maximum of roughly $C_T \approx 0.1417$ (about 0.4% above baseline) near generation 23 with a second, slightly lower peak near generation 34, before declining back through the baseline around generation 39-40 and settling into a lower, still-oscillatory band for the remainder of the run, ending at $C_T \approx 0.1402$ by generation 100, a net change of -0.62% relative to baseline. Unlike the smooth, monotonic $C_Q$ trace, the $C_T$ history is visibly oscillatory generation-to-generation rather than steadily convergent; this is a direct consequence of the fitness formulation of Eq. (19), in which thrust is not held to a fixed target but is instead free to drift anywhere inside the ±2% tolerance band at no fitness cost, so that elitism preserves whichever thrust value happens to accompany the lowest-torque individual found so far rather than actively driving $C_T$ toward any particular value. Only once the population has converged on a narrow region of low-torque designs late in the run does the thrust trace settle down, ending close to the baseline largely because a near-baseline thrust was, incidentally, achievable by the lowest-torque individuals in that late-generation region of the design space.

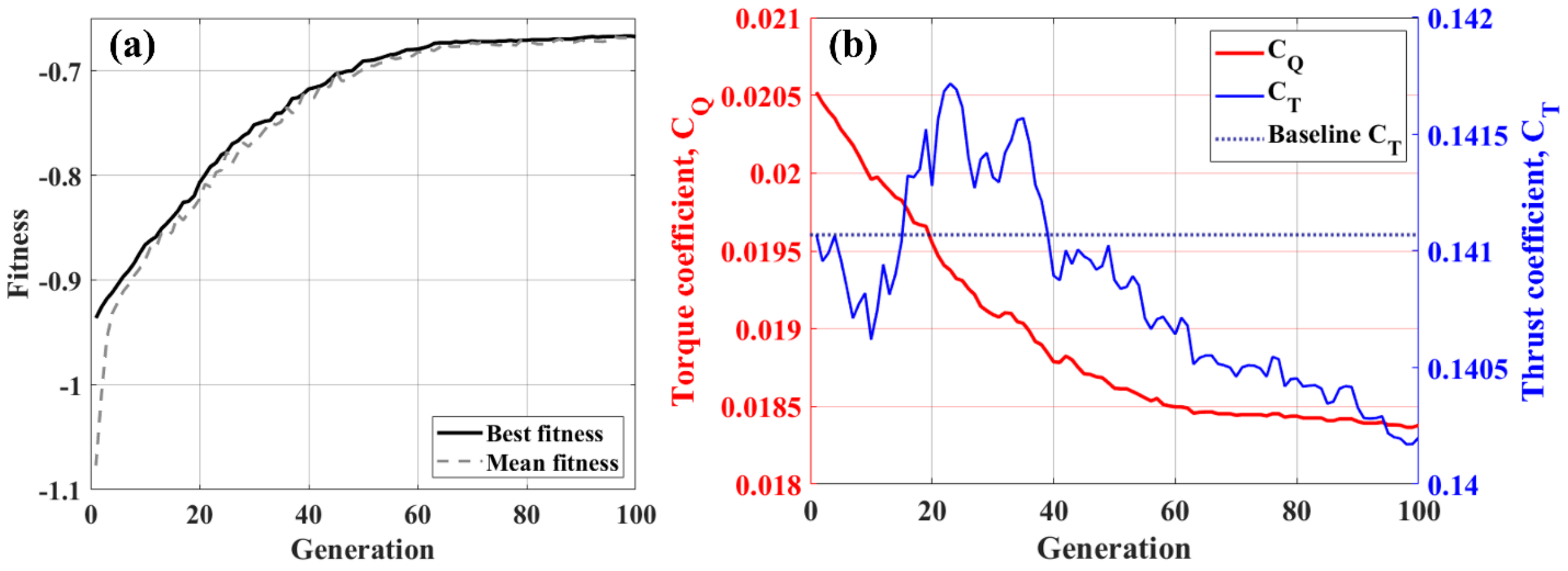

**Fig. 3. (a) Best and mean GA fitness versus generation; (b) $C_Q$ and $C_T$ of the best-found individual versus generation**

## B. Optimized Chord and Twist Distributions

Figure 4 compares the baseline and GA-optimized chord and twist distributions. For chord (Fig. 4a), the optimizer increases c/R across nearly the entire inboard-to-mid span: the root value at r/R = 0.2 rises slightly, and the increase grows toward mid-span, where the GA-optimized curve peaks near r/R ≈ 0.5 at c/R ≈ 0.19 versus ≈ 0.183 for the baseline. The two curves cross near r/R ≈ 0.8, and only outboard of this point does the optimized chord fall below the baseline, tapering more steeply to a narrower tip. For twist (Fig. 4b), the optimized and baseline distributions are nearly coincident from r/R = 0.2 to about 0.8; the optimizer leaves the inboard and mid-span twist essentially unchanged and only departs from the baseline near the tip, where twist decreases sharply, reaching roughly 3° at r/R = 1 compared to about 9.5° for the baseline. Physically, this combination (a fuller, higher-chord blade over the inboard-to-mid span paired with a narrower, sharply de-twisted tip) lets the optimizer boost thrust production from the inboard stations, where induced losses are smallest, while aggressively unloading the tip to suppress the tip-vortex-driven induced-torque and loss penalties that dominate as $r/R \rightarrow 1$. This is the three-dimensional DVM analogue of the spanwise-loading redistribution achieved through chord tapering and nonlinear twist in the Adkins–Liebeck procedure of the companion study [8], although here the redistribution is found by direct multi-point search over a fully resolved vortex-ring circulation field rather than by enforcing the Betz optimum loading condition analytically.

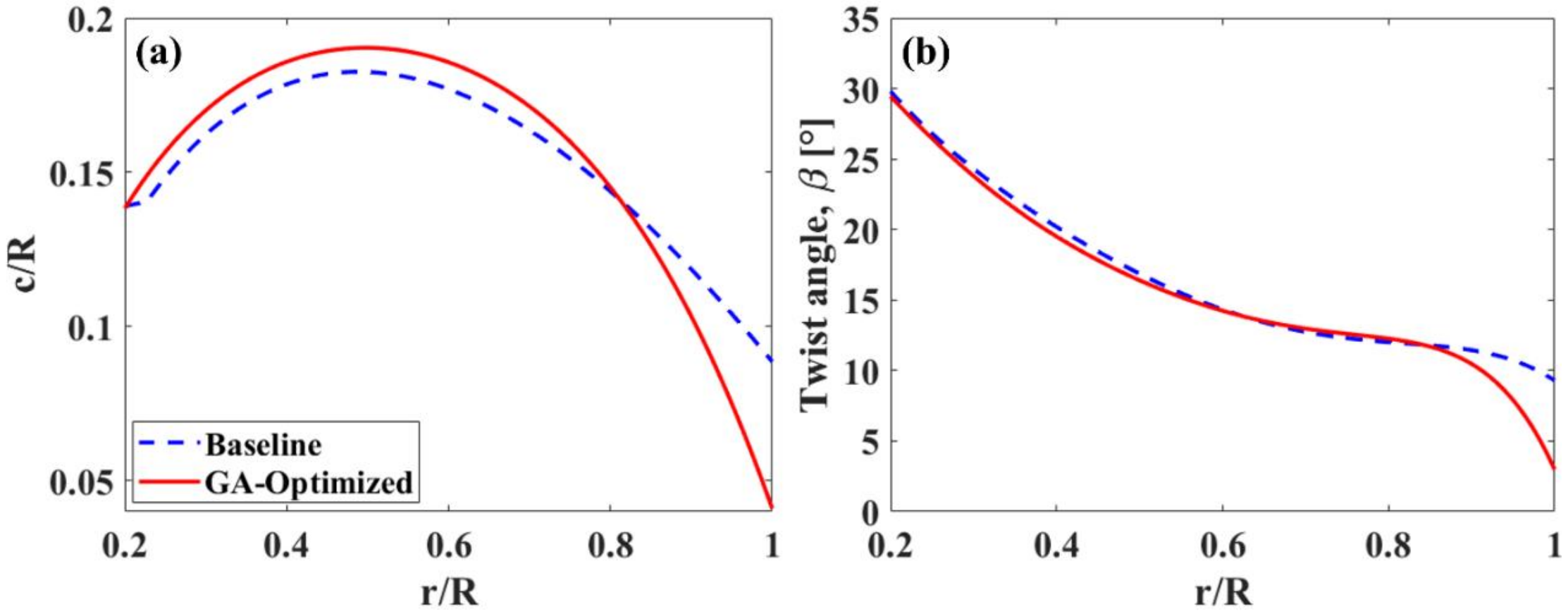

**Fig. 4. (a) Baseline and GA-optimized chord distribution; (b) baseline and GA-optimized twist distribution.**

## C. Sectional Loading, Reynolds Number, and Angle of Attack

Figure 5 compares the sectional thrust gradient dT/dr and torque gradient dQ/dr along the span for the baseline and optimized blades, obtained directly from the panel-resolved pressure distribution of Eq. (7). The optimized blade redistributes loading inboard and reduces the peak of the torque gradient noticeably more than it reduces the peak of the thrust gradient, which is the direct mechanism by which the optimizer achieves a near-constant thrust at substantially lower torque: a thinner, lower-pitched outboard section still develops useful thrust at the high local dynamic pressure found there, but with a much smaller induced-torque contribution.

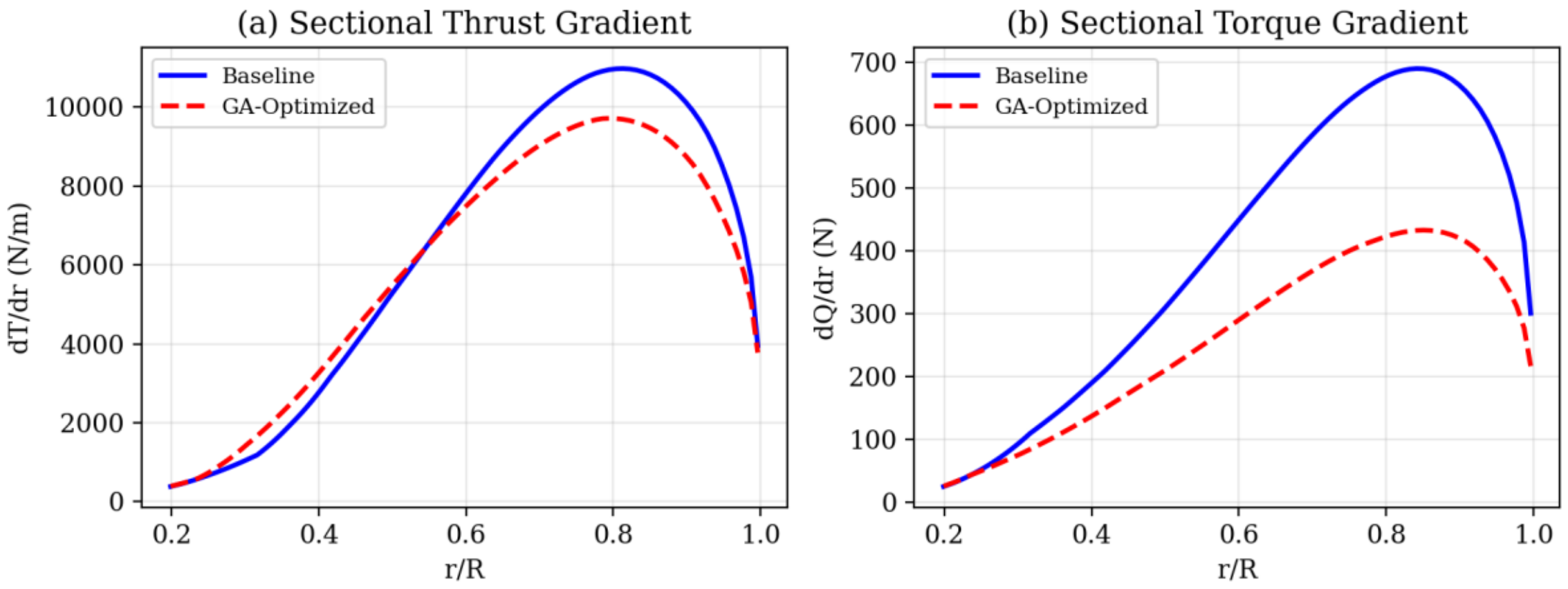

**Fig. 5. Sectional thrust gradient $dT/dr$; (b) sectional torque gradient $dQ/dr$, for the baseline and GA-optimized blades.**

## D. Overall Performance Comparison

Table 3 summarize the integrated baseline and optimized performance. The optimized blade reduces torque and power by 10.43%, increasing propulsive efficiency from 66.48% to 73.78%, a gain of 7.30 percentage points, while thrust is matched to within 0.62% of the baseline, well inside the ±2% tolerance band of the fitness function.

**Table 3. Baseline (companion-study optimized geometry [8]) vs. present GA-optimized blade performance.**

| Quantity | Baseline | GA-optimized | % Change |
| --- | --- | --- | --- |
| $C_T$ | 0.14107 | 0.14020 | −0.62% |
| $C_Q$ | 0.02052 | 0.01838 | −10.43% |
| $C_P$ | 0.12892 | 0.11547 | −10.43% |
| $\eta$ | 66.48% | 73.78% | +7.30 |

## E. The Thrust-Constraint / Torque-Reduction Trade-off

Unlike a scenario in which the optimizer is forced to trade thrust accuracy for torque reduction, the result above shows the GA converging on a design that satisfies the thrust-matching requirement comfortably: a 0.62% thrust deviation is well within the nominal ±2% tolerance band of Eq. (17), so the quadratic penalty term of Eq. (19) remains negligible at the optimum, and essentially the full fitness signal is available to drive torque reduction. This indicates that, starting from an already-optimized baseline [8], a further 10.43% torque reduction is achievable purely through fine redistribution of the chord and twist within the existing thrust envelope. The controls available to the designer, the penalty weight on thrust violation (currently 8.0) and the tolerance band (currently ±2%), remain relevant in principle: if a wider search of the design space caused the optimizer to approach or exceed the tolerance band, increasing the penalty weight, tightening the tolerance band, or replacing the soft quadratic penalty with an outright fitness-rejection scheme for thrust-violating individuals would each push the optimizer toward stricter thrust compliance, at the cost of recovering less of the available torque reduction. For the present rotor and baseline, however, the near-exact thrust match achieved here suggests that the GA has located a genuinely favorable redistribution of blade loading rather than merely exploiting the penalty formulation's tolerance for thrust shortfall.

## F. Circulation Distribution

The instantaneous spanwise and chordwise circulation distribution predicted by the DVM framework for the GA-optimized blade at the design condition ($J = 0.6076$) is shown in Fig. 6. Across all five blades, the circulation $\Gamma$ spans roughly 10-50 $m^2/s$ and remains strongly positive over the entire blade surface. A thin green band of reduced circulation ($\Gamma \approx$ 15-20 $m^2/s$) traces the perimeter of each blade leading edge, trailing edge, root, and tip consistent with the requirement that bound circulation fall off toward the edges of a finite lifting surface, while the interior of the blade is dominated by a broad, comparatively uniform core of high circulation ($\Gamma \approx 40\text{-}50$ $m^2/s$, dark orange to red) that extends over most of the inboard-to-outboard span before narrowing and dropping off toward the tip rather than tapering gradually. This distribution is a direct signature of the optimized geometry: the fuller chord retained over the inboard and mid-span sections sustains strong, thrust-producing circulation where induced losses are lowest, while the sharply de-twisted, narrower tip suppresses circulation buildup toward the blade end, consistent with the optimizer's strategy of unloading the tip to curb tip-vortex-driven induced-torque losses. Beneath the rotor disc, the trailed wake forms a dense, tightly-wound helical structure that remains nearly axisymmetric and contracts only modestly as it convects downstream, reflecting the low wake skew angle typical of this near-axial-flight condition; some fraying and irregularity are visible in the far wake toward the bottom of the domain, consistent with the accumulated numerical scatter expected after many turns of Lagrangian wake convection rather than any physical instability. Overall, the circulation distribution confirms that the sectional loading redistribution driving the GA's torque reduction is achieved without introducing any non-physical circulation reversal, and that the solver continues to produce a coherent, well-organized helical wake for the optimized geometry.

The instantaneous spanwise and chordwise circulation distribution predicted by the DVM framework for the GA-optimized blade at the design condition ($J = 0.6076$) is shown in Fig. 6. Across all five blades, the circulation $\Gamma$ spans roughly 10-50 $m^2/s$ and remains strongly positive over the entire blade surface. A thin green band of reduced circulation ($\Gamma \approx 15\text{-}20$ $m^2/s$) traces the perimeter of each blade leading edge, trailing edge, root, and tip consistent with the requirement that bound circulation fall off toward the edges of a finite lifting surface, while the interior of the blade is dominated by a broad, comparatively uniform core of high circulation ($\Gamma \approx 40\text{-}50\ m^2/s$, dark orange to red) that extends over most of the inboard-to-outboard span before narrowing and dropping off toward the tip rather than tapering gradually. This distribution is a direct signature of the optimized geometry: the fuller chord retained over the inboard and mid-span sections sustains strong, thrust-producing circulation where induced losses are lowest, while the sharply de-twisted, narrower tip suppresses circulation buildup toward the blade end, consistent with the optimizer's strategy of unloading the tip to curb tip-vortex-driven induced-torque losses. The spanwise gradient in this bound circulation is also what feeds the trailed wake directly beneath the disc: in a discrete vortex formulation, the strength of each trailed wake filament is set by the spanwise change in bound circulation between adjacent panels, while the strength of each shed filament reflects the temporal change in bound circulation from one time step to the next; once a filament leaves the trailing edge, its strength is frozen by Helmholtz's theorem [31], so it convects downstream unchanged apart from its induced motion. Beneath the rotor disc, the trailed wake accordingly forms a dense, tightly-wound helical structure that remains nearly axisymmetric and contracts only modestly as it convects downstream, reflecting both the low wake skew angle typical of this near-axial-flight condition and the fact that the frozen filament strengths simply preserve the spanwise circulation gradient set at the blade; some fraying and irregularity are visible in the far wake toward the bottom of the domain, consistent with the accumulated numerical scatter expected after many turns of Lagrangian wake convection rather than any physical instability. Overall, the circulation distribution confirms that the sectional loading redistribution driving the GA's torque reduction is achieved without introducing any non-physical circulation reversal, and that the solver continues to produce a coherent, well-organized helical wake for the optimized geometry.

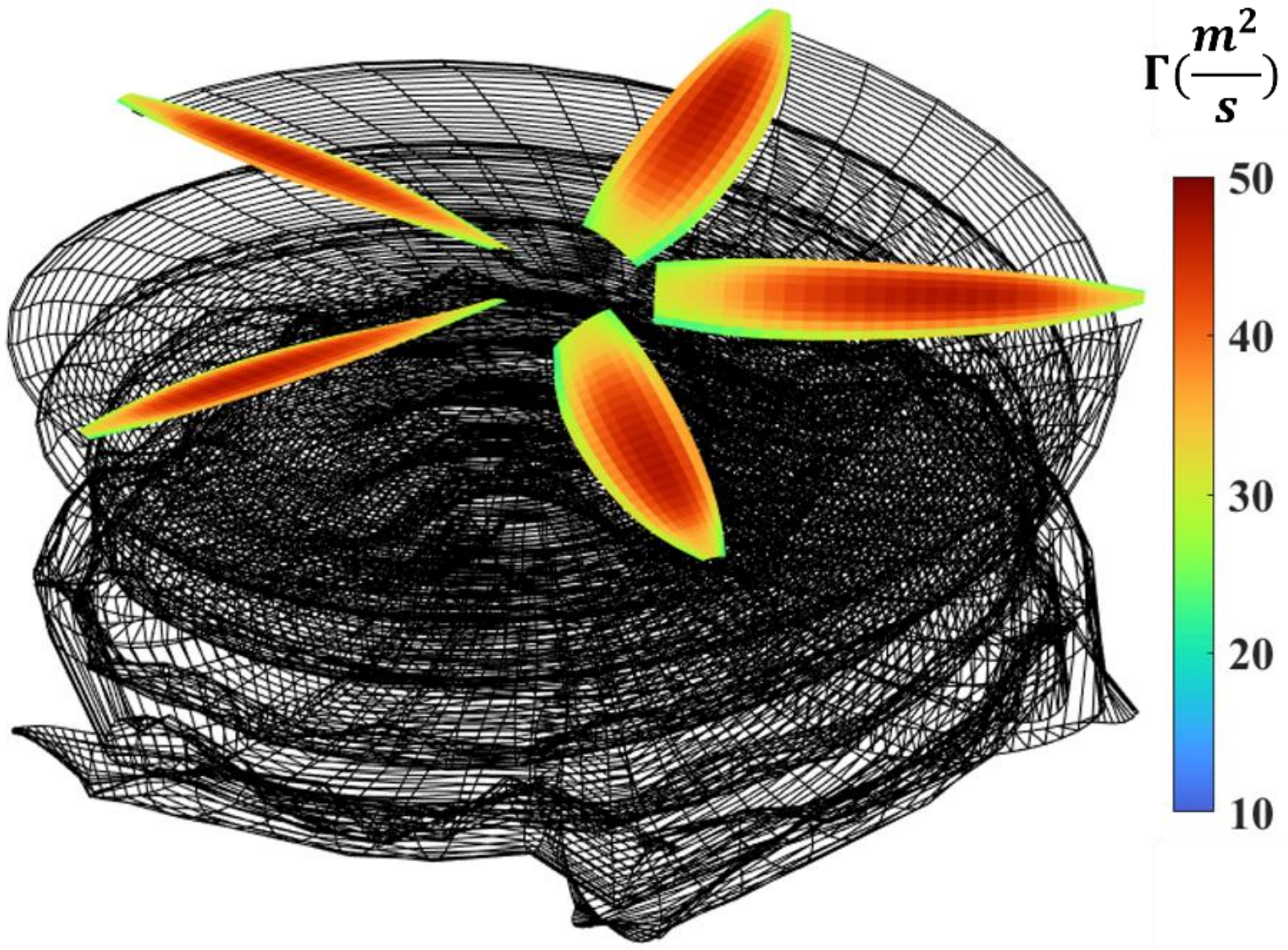

**Fig. 6. Spanwise circulation distribution for the vertical-flight condition (DVM): $J$ = 0.6076, $\rho$ = 1.225 $kg/m^3$, and $\nu$ = $1.5 \times 10^{-5}$ $m^2/s$.**

## G. DVM - CFD Comparison

To further corroborate the DVM predictions against the CFD solution at the same operating condition, the spanwise bound-circulation field obtained from the DVM is compared against the vorticity magnitude field obtained from the CFD solution for the GA-optimized five-bladed rotor, as shown in Fig.7. The two quantities are formally related through Stokes' theorem, since the circulation $\Gamma$ around a closed contour $C$ equals the flux of $\omega = \nabla \times V$ through any surface $S$ bounded by that contour,

$$\Gamma = \oint CV \cdot dl = \iint S\,(\nabla \times V) \cdot dA = \iint S\omega \cdot dA, \quad (20)$$

This relationship is reflected clearly in the root-to-midspan comparison: both fields exhibit the same qualitative spanwise pattern, rising from a low-circulation, low-vorticity root region to a broad plateau of near-uniform, high-intensity loading across the mid-to-outboard span. Toward the blade tip, however, the two fields diverge in a manner that is physically consistent rather than contradictory. The DVM-predicted bound circulation falls off toward the tip, consistent with the Kutta condition, which requires the bound vortex strength to vanish at the free edge of a lifting surface. The CFD vorticity magnitude, by contrast, remains high close to the top of the colour scale almost all the way to the tip, with the low-magnitude region confined mainly to the root/hub area. This is not a disagreement between the two solutions but a difference in what each field represents: the DVM circulation is the panel-lumped strength of the bound vortex sheet itself, which must go to zero at the tip, whereas the CFD vorticity magnitude also captures the concentrated shear of the rolling-up tip vortex and the finite-thickness boundary layer, both of which sustain locally intense vorticity right at the tip even as the underlying bound circulation collapses. The vanishing bound $\Gamma$ predicted by the DVM at the tip is therefore consistent with, rather than contradicted by, the persistently high $|\omega|$ resolved by the CFD in that same region the two are complementary signatures of the tip-vortex roll-up process, one measured on the blade surface and the other in the surrounding flow field. This behavior is consistent with the rotor-wake literature, where the concentrated tip vortex is identified as the wake structure with the highest contribution to the flow field, even as the blade's own bound circulation tapers to zero at the tip [32]. The close correspondence over the root-to-outboard span, together with a physically consistent tip-region behavior, provides further qualitative confirmation that the inviscid, panel-resolved DVM captures the dominant lift-generating bound-vorticity distribution of the optimized rotor blade with good fidelity relative to the higher-fidelity CFD solution.

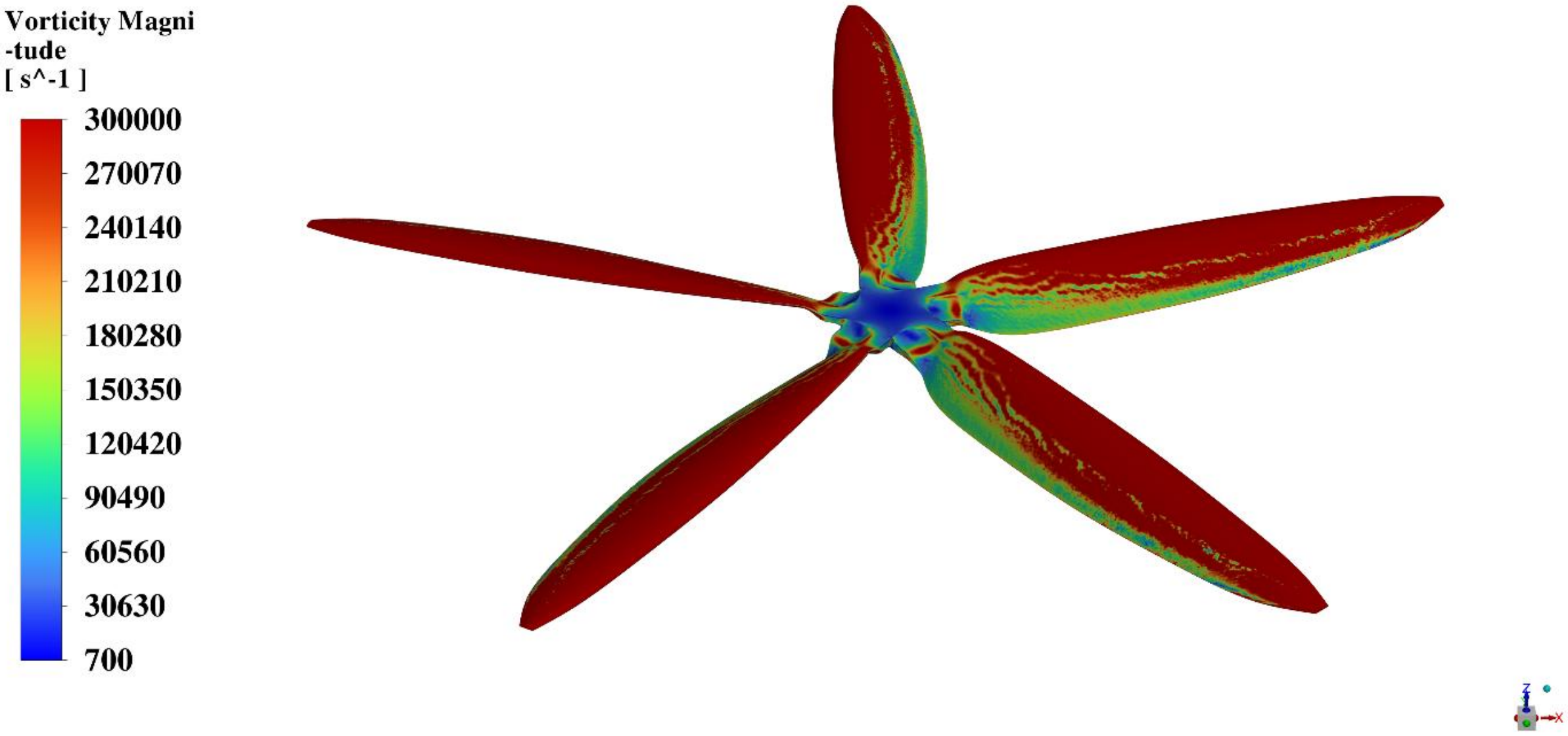

**Fig. 7. Vorticity magnitude distribution for the vertical-flight condition (CFD): $J$ = 0.6076, $\rho$ = 1.225 $kg/m^3$, and $\nu$ = $1.5 \times 10^{-5}$ $m^2/s$.**

**Table 4. Comparison of DVM and CFD: $J$ = 0.6076, $\rho$ = 1.225 $kg/m^3$, and $\nu$ = $1.5 \times 10^{-5}$ $m^2/s$.**

| Quantity | GA-optimized DVM | GA-optimized CFD | % Change |
| --- | --- | --- | --- |
| $C_T$ | 0.1402 | 0.136 | -2.99 |
| $C_Q$ | 0.01838 | 0.0193 | 5.005 |

Beyond this qualitative agreement in the spanwise circulation and vorticity fields, the DVM predictions are also confirmed quantitatively at the integrated blade-loading level. Table 4 compares the thrust and torque coefficients obtained from the GA-optimized DVM solution against those from the corresponding GA-optimized CFD solution at the same operating condition. The thrust coefficient predicted by the DVM ($C_T$ = 0.1402) is within 2.99% of the CFD value ($C_T$ = 0.136), while the torque coefficient ($C_Q$ = 0.01838 for DVM versus 0.0193 for CFD) differs by 5.005%, confirming that the close spanwise agreement observed between the circulation and vorticity fields translates directly into accurate integrated aerodynamic loads for the GA-optimized rotor blade. The consistent sign and magnitude of the small CFD over-prediction in torque relative to DVM is also physically consistent with the DVM's formulation: because the vortex-ring method does not resolve the boundary-layer effects captured by the CFD's RANS solution, it is expected to slightly under-predict torque (and the associated power) while still capturing the dominant, circulation-driven thrust production with high fidelity. Taken together, the vorticity and circulation field comparison and the integrated $C_T - C_Q$ agreement provide complementary evidence spatial and aggregate, respectively that the three-dimensional DVM solver used within the GA optimization loop reproduces the aerodynamics of the optimized rotor blade with a level of accuracy consistent with its validation against experimental and CFD benchmarks.

# VI. CONCLUSION

This study developed and demonstrated a real-coded genetic algorithm for global chord and twist optimization of an eVTOL rotor blade, using a three-dimensional discrete vortex method (DVM) as the inner-loop aerodynamic model directly inside the optimization loop rather than as a downstream check. The principal findings are summarized as follows:

- A 16-variable control-point parameterization of chord and twist perturbations, smoothed by a moving-average filter and mapped onto the blade by shape-preserving PCHIP interpolation, together with absolute geometric clip bounds on the fully decoded blade, provides a compact yet expressive search space that produces smooth, manufacturable, and geometrically admissible chord and twist distributions by construction.

- Coupling the GA directly to a three-dimensional vortex-ring DVM captures the tip-loading roll-off and spanwise/chordwise coupling of the bound circulation directly from the panel-resolved solution, obtained by solving the Biot-Savart influence-coefficient.

- This aerodynamic model was validated at two levels: against wind-tunnel and CFD data for a forward-thrust propeller test article, giving deviations of 2.0-5.1% in the thrust and torque coefficients and 7.99-14.13%; and, for the vertical-lift rotor optimized in this paper, through a direct comparison of the DVM's spanwise circulation field against the CFD-resolved vorticity magnitude field at the same operating condition, which showed closely matching root-to-tip loading trends, and through integrated-load agreement with GA-optimized CFD results ($C_T$ within 2.99% and $C_Q$ within 5.005% of CFD).

- Simulated binary crossover, polynomial mutation, tournament selection, and elitism converge the population within 100 generations to a blade design that reduces torque and power by 10.43% relative to the baseline, increasing propulsive efficiency from 66.48% to 73.78% at the high-inflow vertical-flight benchmark condition studied, starting from an already-optimized baseline geometry.

- The penalty-based thrust constraint is satisfied comfortably at the optimum, with thrust matched to within 0.62% of the baseline, well inside the ±2% tolerance band; the torque reduction is therefore achieved through genuine redistribution of the chord and twist within the existing thrust envelope rather than by trading away thrust accuracy, though the penalty weight and tolerance band remain available as tuning controls if a broader search were to approach the tolerance limit.

Future work will extend the present control-point parameterization to include aerofoil shape and sweep, and will explore reintroducing a sub-population (deme-style) pre-conditioning stage once the search space is broadened beyond chord and twist alone, where the risk of premature convergence from a single random initialization is expected to increase.

**Funding Statement:**

The authors received no specific grant or funding from any external funding agency for this research. Financial support for the authors' employment was provided by Ubifly Technologies Private Limited.

**Data Availability Statement:**

The data that support the findings of this study are available from the corresponding author upon reasonable request.

# REFERENCES

[1] L. Hu, X. Yan, and Y. Yuan, “Development and challenges of autonomous electric vertical take-off and landing aircraft,” *Heliyon*, vol. 11, no. 1, 2025.

[2] W. Li, R. Cheng, H. Huang, A. Garg, and L. Gao, “Energy consumption modeling and optimization of an eVTOL aircraft: Integrating weight, motor, and battery dynamics,” *Energy*, vol. 325, p. 136229, 2025.

[3] S. Shahjahan, A. Gong, A. Moore, and D. Verstraete, “Optimisation of proprotors for tilt-wing eVTOL aircraft,” *Aerosp. Sci. Technol.*, vol. 144, p. 108835, 2024.

[4] N. Qiao, T. Ma, J. Fu, L. Zhang, X. Wang, and P. Xue, “Rapid blade shape optimization for contra-rotating propellers for eVTOL aircraft considering the aerodynamic interference,” *Aerospace*, vol. 10, no. 1, p. 54, 2023.

[5] H. Glauert, “Airplane propellers,” in *Aerodynamic Theory: A General Review of Progress Under a Grant of the Guggenheim Fund for the Promotion of Aeronautics*, Springer, 1935, pp. 169–360.

[6] L. Prandtl, “Uber Flussigkeitsbewegung bei sehr kleiner Reibung,” *Verhandl. 3rd Int. Math. Kongr. Heidelberg (1904), Leipzig*, 1905.

[7] C. N. Adkins and R. H. Liebeck, “Design of optimum propellers,” *J. Propuls. Power*, vol. 10, no. 5, pp. 676–682, 1994.

[8] R. Kumar and R. Pathmanabhan, “Design Optimization of eVTOL Propellers using a Viscous-Extension Discrete Vortex Method,” *arXiv preprint arXiv:2604.16501*, 2026.

[9] M. Tai, W. Lee, D. Kim, and D. Park, “Improvements in robustness and versatility of blade element momentum theory for UAM/AAM applications,” *Aerospace*, vol. 12, no. 8, p. 728, 2025.

[10] M. L. Ruh and J. T. Hwang, “Fast and robust computation of optimal rotor designs using blade element momentum theory,” *AIAA Journal*, vol. 61, no. 9, pp. 4096–4111, 2023.

[11] R. M. Erhard and J. J. Alonso, “Multi-fidelity Bayesian optimization of a coaxial rotor for eVTOL aircraft,” in *AIAA SCITECH 2024 Forum*, 2024, p. 2506.

[12] T. Zhang, G. N. Barakos, and M. Foster, “Multi-fidelity aerodynamic design and analysis of propellers for a heavy-lift eVTOL,” *Aerosp. Sci. Technol.*, vol. 135, p. 108185, 2023.

[13] K. Deep, K. P. Singh, M. L. Kansal, and C. Mohan, “A real coded genetic algorithm for solving integer and mixed integer optimization problems,” *Appl. Math. Comput.*, vol. 212, no. 2, pp. 505–518, 2009.

[14] S. Katoch, S. S. Chauhan, and V. Kumar, “A review on genetic algorithm: past, present, and future,” *Multimed. Tools Appl.*, vol. 80, no. 5, pp. 8091–8126, 2021.

[15] J. W. Lim, L. D. Allen, R. B. Haehnel, and I. D. Dettwiller, “An examination of aerodynamic and structural loads for a rotor blade optimized with multi-objective genetic algorithm,” in *Vertical Flight Society’s 77th Annual Forum & Technology Display*, 2021, pp. 10–14.

[16] Y. Wenren, J. W. Lim, L. D. Allen, R. B. Haehnel, and I. D. Dettwiller, “Helicopter Rotor Blade Planform Optimization Using Parametric Design and Multi-Objective Genetic Algorithm,” in *Vertical Flight Society 78th Annual Forum and Technology Display*, The Vertical Flight Society, 2022.

[17] A. Sedelnikov *et al.*, “Algorithm for propeller optimization based on differential evolution,” *Computation*, vol. 12, no. 3, p. 52, 2024.

[18] J. Kou and W. Zhang, “Data-driven modeling for unsteady aerodynamics and aeroelasticity,” *Progress in Aerospace Sciences*, vol. 125, p. 100725, 2021.

[19] S. Narsipur, K. Ramesh, A. Gopalarathnam, and J. R. Edwards, “Discrete vortex modeling of perching and hovering maneuvers: S. Narsipur et al.,” *Theor. Comput. Fluid Dyn.*, vol. 37, no. 4, pp. 445–464, 2023.

[20] S. Narsipur, A. Gopalarathnam, and J. R. Edwards, “Low-order modeling of dynamic stall on airfoils in incompressible flow,” *AIAA Journal*, vol. 61, no. 1, pp. 206–222, 2023.

[21] H. Ramanathan and A. Gopalarathnam, “Prediction of leading-edge-vortex initiation using criticality of the boundary layer,” *Theor. Comput. Fluid Dyn.*, vol. 37, no. 3, pp. 397–420, 2023.

[22] S. Sudharsan, S. Narsipur, and A. Sharma, “Evaluating dynamic stall-onset criteria for mixed and trailing-edge stall,” *AIAA Journal*, vol. 61, no. 3, pp. 1181–1196, 2023.

[23] R. Kumar, S. S. Padhee, and D. Samanta, “Aerodynamic performance and flow mechanism of 3D flapping wing using discrete vortex method,” *J. Fluids Struct.*, vol. 127, no. December 2023, p. 104128, 2024, doi: 10.1016/j.jfluidstructs.2024.104128.

[24] R. Kumar and D. Samanta, “Numerical simulation of bending and length-varying flapping wing using discrete vortex method,” *International Journal of Modern Physics C*, vol. 35, no. 6, pp. 1–30, 2024, doi: 10.1142/S0129183124500670.

[25] R. Kumar, S. S. Padhee, and D. Samanta, “Numerical simulations of bio-inspired approaches to enhance underwater swimming efficiency,” *Physics of Fluids*, vol. 36, no. 5, 2024, doi: 10.1063/5.0201926.

[26] Q. Zou, C. Zhou, C. Zhu, Z. Zhang, and J. Fan, “Discrete vortex method-based fish-like locomotion modeling,” *IEEE Journal of Oceanic Engineering*, vol. 49, no. 2, pp. 390–402, 2024.

[27] E. Alvarez and A. Ning, “Meshless Large Eddy Simulation of Rotor-Wing Interactions with Reformulated Vortex Particle Method,” *AIAA Scitech*, 2022.

[28] E. J. Alvarez, *Reformulated vortex particle method and meshless large eddy simulation of multirotor aircraft*. Brigham Young University, 2022.

[29] K. Deb and M. Goyal, “A combined genetic adaptive search (GeneAS) for engineering design,” *Computer Science and informatics*, vol. 26, pp. 30–45, 1996.

[30] K. Deb and R. B. Agrawal, “Simulated binary crossover for continuous search space,” *Complex systems*, vol. 9, no. 2, pp. 115–148, 1995.

[31] J. Katz and A. Plotkin, *Low-speed aerodynamics*, vol. 13. Cambridge university press, 2001.

[32] H. Lee, B. Sengupta, M. S. Araghizadeh, and R. S. Myong, “Review of vortex methods for rotor aerodynamics and wake dynamics,” Dec. 01, 2022, *Springer*. doi: 10.1186/s42774-022-00111-3.